%% file: main.tex
\documentclass[11pt,a4paper]{article}
\usepackage[margin=25mm]{geometry}
\usepackage[T1]{fontenc}
\usepackage{lmodern,microtype,amsmath,amssymb,amsthm,enumitem,bbm}
\usepackage{booktabs, makecell, tabularx}
\usepackage[hidelinks]{hyperref}
\usepackage{tikz, float}

\setlist{nosep,leftmargin=*}
\newtheorem{theorem}{Theorem}
\newtheorem{lemma}{Lemma}
\newtheorem{corollary}{Corollary}
\newtheorem{definition}{Definition}
\newcommand{\OPT}{\operatorname{OPT}}
\newcommand{\ALG}{\operatorname{ALG}}

\title{Optimal 2-Competitive Online Exploration of Unicyclic Graphs}
\author{
    Robin Fritsch \\[4pt]
    \normalsize Offchain Labs \\[2pt]
    \small\texttt{rfritsch@ethz.ch}
}
\date{}

\usepackage{verbatim}

\begin{document}
\maketitle

\begin{abstract}
    This paper studies the online graph exploration problem, in which an explorer must visit all vertices of an initially unknown graph while aiming to minimize the total traversal cost.
    The explorer starts and finishes at a designated start vertex, and edges become visible to the explorer when it visits one of its endpoints.

    For unicyclic graphs, i.e., graphs that contain exactly one cycle, we prove the 2-competitiveness of an exploration algorithm.
    This improves upon the previously best-known upper bound of 2.5 and closes the gap to the known lower bound of 2.
\end{abstract}

\section{Introduction}

Many practical exploration tasks, such as robots navigating an unknown environment or agents exploring a network, can be modeled as the exploration of an initially unknown graph.

In the online graph exploration problem, introduced by Kalyanasundaram and Pruhs \cite{kalyanasundaram1994}, an explorer must visit all vertices of an initially unknown, connected, undirected graph with nonnegative edge weights. The explorer starts and ends at a designated vertex in the graph. Upon first visiting a vertex, the agent learns the identifiers of its neighbors and the corresponding edge weights. The objective is to minimize the total traversal cost.

Competitive analysis evaluates online algorithms by comparing their cost with the optimal solution of the corresponding offline problem.
In the case of graph exploration, this is the traveling salesperson problem.
An online algorithm is called \emph{$c$-competitive} if its cost is at most $c$-times the optimal offline cost on every instance.
The \emph{competitive ratio} of an online algorithm is the infimum over all $c$ for which the algorithm is $c$-competitive.

Determining the optimal competitive ratio of an online problem involves approaching from two directions:
Establishing a lower bound by showing that no algorithm can achieve a better competitive ratio on certain problem instances, and proving an upper bound by showing that a specific algorithm achieves that competitive ratio.

The optimal competitive ratio for online graph exploration is known for only a few restricted graph classes.
These include cycles, with an optimal competitive ratio of $(1+\sqrt{3})/2 \approx 1.366$ \cite{miyazaki2009}, and tadpole graphs (a cycle with a single path attached to it), with a ratio of 2 \cite{brandt2020}.
Moreover, depth-first search (DFS) achieves the optimal competitive ratio of 1 on trees and of 2 on unweighted graphs \cite{miyazaki2009}.

In this paper, we consider unicyclic graphs, a common generalization of cycles and tadpole graphs.
A unicyclic graph is a connected graph containing exactly one cycle, with arbitrary trees attached to its vertices.
For this graph class, the previously known upper bound was improved from 3 \cite{fritsch2021} to 2.5 in \cite{kobayashi2024}, while the lower bound of 2 carries over from tadpole graphs.
By refining the algorithm and analysis of \cite{kobayashi2024}, we close the remaining gap and establish a matching upper bound of 2.

For general graphs, a substantial gap between the known lower and upper bounds persisted for several decades.
The lower bound remained a small constant (first 2.5 \cite{dobrev2012}, then $10/3$ \cite{birx2021}, and then 4 \cite{baligacs2026lower}), while the best-known upper bound stood at $\mathcal{O}(\log n)$, achieved by several algorithms including Nearest Neighbor \cite{kalyanasundaram1994, megow2012}.
Recent breakthroughs have yielded algorithms with a sublogarithmic, i.e., $\mathcal{O}(\log n/\log\log n)$ \cite{baligacs2026a, klimm2026}, and, subsequently, a constant competitive ratio \cite{baligacs2026b}.

\section{Preliminaries}


An instance of graph exploration consists of a graph $G$ and a designated starting vertex $s$ in $G$.
We consider unicyclic graphs, i.e., finite, connected, simple, undirected graphs with positive edge weights and exactly one cycle $C$.
We call edges on $C$ \emph{cycle edges} and all remaining edges \emph{tree edges}, denoting the set of tree edges by $T$.

For an edge $e$, let $|e|$ denote its weight, i.e., the cost of traversing it, and let $|C|$ denote the total weight of the cycle.
A cycle edge $\ell$ is called \emph{long} if $|\ell| > |C|/2$.
Clearly, there is at most one long edge.

For a visited vertex $v$, let $N(v)$ denote its closest unvisited neighbor (breaking ties by the smallest vertex identifier), or $\bot$ if no such neighbor exists.
We call a visited vertex with at least one unvisited neighbor a \emph{frontier vertex}.

\paragraph{Cost of an optimal offline tour.}

An optimal offline tour of a unicyclic graph traverses every tree edge exactly twice, once in each direction.
On the cycle, an optimal tour either traverses every edge once or omits a maximum-weight edge and traverses every remaining cycle edge twice.
The latter is strictly cheaper if and only if a long edge $\ell$ exists. Hence, the optimal offline cost is
\begin{equation}
 \OPT=
 \begin{cases}
  2(|C|-|\ell|)+2|T|,&\text{if a long edge $\ell$ exists},\\
  |C|+2|T|,&\text{otherwise}.
 \end{cases}
 \label{eq:opt}
\end{equation}

\section{Exploration Algorithm}
The following describes DualExplore, an improvement of the CycleFirst algorithm \cite{kobayashi2024}.
It uses the same first-phase strategy but differs from CycleFirst in its second phase after the cycle has been detected.
Note that \cite{kobayashi2024} proves a lower bound of 2.5 on the competitiveness of CycleFirst, while DualExplore is 2-competitive.

We call the algorithm DualExplore since it maintains two endpoints from which the exploration can continue. These endpoints define a path of already visited vertices, allowing the explorer to decide dynamically whether to extend the exploration locally or switch to the opposite endpoint.


\paragraph{Phase I: Cycle Discovery.}
The phase explores the graph in steps until the graph induced by the visited vertices contains a cycle\footnote{Note that this is only the case once all cycle vertices have been visited, while the cycle is already known to the explorer after all but one cycle vertices had been visited.}.

During this phase, the algorithm maintains two endpoints of a path of edges which we call \emph{base path} $P$.
The explorer is at one of the two endpoints of $P$ at every step of this phase.
Initially, $P=\{s\}$.

The algorithm performs steps according to the following rules.
Denote the endpoints of $P$ before the step as $u,v$ and without loss of generality let the explorer be at $v$.
\begin{enumerate}
 \item \label{item:algo_step1}
 If $u=v$, the explorer moves to the nearest neighbor $N(v)$.
 If that was $v$'s only unvisited neighbor, both endpoints of $P$ are changed to $N(v)$.
 Otherwise, one endpoint remains at $v$ and the second is changed to $N(v)$.
 
 \item  \label{item:algo_step2}
 If $u\neq v$, and $v$ has no unvisited neighbors, the explorer retreats along $P$ until it encounters the first frontier vertex, i.e., the first vertex with an unvisited neighbor. The endpoint at $v$ is changed to this vertex.
 
 \item \label{item:algo_step3}
 If $u\neq v$, and $v$ has an unvisited neighbor, compare the following two options:
 (1) traversing the edge from $v$ to $N(v)$, and (2) traversing the current base  $P$ from $v$ to $u$ and then the edge from $u$ to $N(u)$.
 If option (2) is shorter, the explorer moves along that path to $N(u)$ and the endpoint at $u$ is changed to $N(u)$.
 Otherwise, the explorer moves along the edge from $v$ to $N(v)$ and the endpoint at $v$ is changed to $N(v)$.
\end{enumerate}

\paragraph{Phase II: Visit and Return.}
Let $x$ be the explorer's final position and $P$ the final base path at the end of Phase I.
Let $P_s$ be the shortest path from $s$ to $P$.
Construct these walks using known edges:
\begin{enumerate}[label=\(R_{\arabic*}\):]
 \item From the explorer's walk during Phase I, remove all edges not in $P$ and reverse it resulting in a $x$-to-$P_s$ walk.
    Then append $P_s$.
 \item If a long edge exists, form the known tree $C / \{\ell\} \cup\{\text{tree edges of }P\}$ and traverse it starting in $x$ and finishing at $P_s$, visiting every vertex.
    Such a traversal follows the path from $x$ to $P_s$, exploring each side branch by DFS before proceeding.
    Finally, append $P_s$.
\end{enumerate}
Choose the shorter available walk. While following it, explore every unvisited attached tree by DFS.


\input{algo_phase_I}

\subsection{Proof of Correctness}

We prove several properties of the algorithm's behavior to prove its correctness.

\begin{lemma}\label{lem:frontier_vertices}
    Throughout Phase I, all frontier vertices, i.e., all visited vertices with an unvisited neighbor, lie on the base path.
\end{lemma}
\begin{proof}
    This follows by induction.
    It is true initially when $P=\{s\}$, and remains true for all three types of steps the algorithm performs in Phase I:
    First, note that in every step the only vertex that can newly emerge as a frontier vertex is the newly visited vertex - and this is always added to $P$.
    Furthermore, no frontier vertex is removed from $P$:
    Steps of type \ref{item:algo_step1} only remove $v$ from $P$ if it no longer has unvisited neighbors.
    For steps of types \ref{item:algo_step2}, the retreat stops at the first frontier vertex, so all vertices which are removed from $P$ have no unvisited neighbors.
    Finally, steps of type \ref{item:algo_step3} do not remove vertices from $P$.
\end{proof}

\begin{lemma}\label{lem:cycle_vertices}
    Throughout Phase I, all visited cycle vertices remain on the base path $P$.
\end{lemma}
\begin{proof}
    Before Phase I terminates, the visited cycle vertices, if any, form a simple path along the cycle. Let us call it the \emph{cycle-edge-path}.
    In particular, the two endpoints of the cycle-edge-path are frontier vertices since a neighboring cycle vertex remains unvisited for both.
    The two endpoints are on $P$ by Lemma \ref{lem:frontier_vertices}.
    The path $P$ must also include the full cycle-edge-path since this is the only simple path that connects the two cycle-edge-path endpoints in the visited graph.
\end{proof}

\begin{lemma}\label{lem:retreats}
    Retreats occur only along tree edges and permanently remove the traversed edge from the base path.
\end{lemma}

\begin{proof}
    Consider the retreat along an edge from $b$ to $a$.
    Before Phase 1 ends, the subgraph induced by visited vertices is a tree.
    So this subgraph consists of two components connected only by the $a-b$ edge. Let $T_b$ be the component that contains $b$.
    After the explorer retreats from $b$ to $a$, the base path contains no more vertices of $T_b$.
    Hence, by Lemma \ref{lem:frontier_vertices}, $T_b$ contains no frontier vertices.
    This has two implications.
    First, the $a-b$ edge must be a tree edge: If it was a cycle edge, $T_b$ would contain a frontier vertex until all cycle vertices have been visited, i.e. at all times during Phase I.
    Second, since all of $T_b$ has been visited, the explorer will not again traverse the edge between $a$ and $b$ during Phase I. In particular, the edge will never be added to the base path again.
\end{proof}

\begin{corollary}\label{cor:cycle_vertices}
    When Phase I terminates, all cycle vertices and all traversed cycle edges belong to the final base path $P$.
\end{corollary}

\begin{proof}
    The vertices statement follows from Lemma \ref{lem:cycle_vertices}, since Phase I terminates when all cycle vertices have been visited.
    The edges statement holds because these edges are added to $P$ when traversed and never removed as no retreat occurs along them by Lemma \ref{lem:retreats}.
\end{proof}

\begin{lemma}\label{lem:unoccupied_endpoint}
    Throughout Phase I, the endpoint of the base path not occupied by the explorer is a frontier vertex.    
\end{lemma}

\begin{proof}
    When the explorer moves away from an endpoint with a switch, an unvisited neighbor remains.
    This neighbor cannot be visited along a different edge -- otherwise the explorer has moved all around a cycle to reach it, and Phase I terminates.
    So the neighbor remains unvisited, i.e., a frontier vertex, while the neighboring endpoint remains an unoccupied endpoint.
\end{proof}

\begin{theorem}\label{thm:algo_correctness}
    On unicyclic graphs, DualExplore terminates, visits all vertices, and returns to the start.
\end{theorem}

\begin{proof}
    \textbf{Phase I is feasible:}
    We argue that, as long as there is an unvisited vertex in the graph during Phase I, a step can be performed.
    The existence of an unvisited vertex, implies the existence of a frontier vertex in the graph.
    By Lemma \ref{lem:frontier_vertices} the frontier vertex lies on base path which means one of the three step types can be performed.

    \textbf{Phase I terminates:}
    Every iteration either discovers a new vertex or permanently removes vertices from $P$. Both can happen only finitely many times.

    \textbf{Phase II is feasible:}
    We establish that $R_1$ is well-defined: Since the final base $P$ contains all cycle vertices (Corollary \ref{cor:cycle_vertices}), for every vertex in graph, there exists a unique (possibly empty) shortest path to $P$. So $P_s$ is well defined.
    Furthermore, since $P$ contains all traversed cycle edges (Corollary \ref{cor:cycle_vertices}), all traversed edges outside $P$ are tree edges.
    Hence, removing such edges from the explorer's Phase I walk results in a walk.

    To see that $R_2$ is well-defined, we need to argue that $C \setminus \{\ell\} \cup \{\text{tree edges of }P\}$ is indeed a tree.
    Since $\ell$ is excluded, it contains no cycle, and since the final base $P$ contains all cycle vertices, it is connected.

    \textbf{Phase II is terminates correctly:}
    Clearly, both $R_1$ and $R_2$ end at the starting point $s$.
    They also both traverse all vertices on $P$.
    By Lemma \ref{lem:frontier_vertices}, this includes all frontier nodes.
    Since the explorer explores every unvisited attached tree by DFS, all graph vertices are visited.
\end{proof}

\section{Proof of Competitive Ratio}

To reason about the costs of Phase I, we introduce the following notation for the explorer's moves.

\begin{description}[
    style=multiline,
    align=left,
    leftmargin=6.25em,
    labelwidth=5.5em,
    labelsep=0.75em,
    font=\normalfont\bfseries,
    itemsep=4pt,
    topsep=4pt,
    parsep=3pt,
    listparindent=0pt
]
    \item[Local move:] The explorer moves from its position $v$ to its nearest neighbor $N(v)$ (in steps of type \ref{item:algo_step1} or \ref{item:algo_step3}).
    \item[Switch:] The explorer moves from $v$ to the nearest neighbor of the other base path endpoint, rather than to $N(v)$ (in a type \ref{item:algo_step3} step).
    
    A switch at $v$ with $y=N(v)$ is \textbf{returning} if a later step of Phase~I begins with the explorer at $v$ and $y$ still being its closest unvisited neighbor.
    Otherwise, the switch is \textbf{non-returning}.
    
    A \textbf{long-edge} switch is a switch whose abandoned local edge is $\ell$. A \textbf{regular-edge} switch is one whose abandoned local edge is not $\ell$.
    \item[Retreat:] The explorer performs a move of type~\ref{item:algo_step2}.
\end{description}

We will assign, i.e., \emph{charge}, every move during Phase I to edges whose weight is at least the cost of the move.
Hence, when denoting the number of charges that edge $e$ receives by $c(e)$, the cost of Phase I is at most
$$\sum_{e} c(e)|e|.$$
Note that all charges are made in retrospect after the algorithm has terminated.

\begin{definition}[Charges]
We charge moves during Phase~I to graph edges as follows.
\begin{center}
    \normalfont
    \renewcommand{\arraystretch}{1.2}
    \begin{tabularx}{\linewidth}{
        @{}l>{\raggedright\arraybackslash}X@{}}
        \toprule
        \textbf{Move type} & \textbf{Charging rule} \\
        \midrule
        Local move
            & Charge to the traversed edge. \\
        Non-returning regular-edge switch
            & Charge the entire move to the abandoned local edge. \\
        Non-returning long-edge switch
            & Charge each traversed edge to itself. \\
        Returning switch
            & Charge each traversed edge to itself. \\
        Retreat
            & Charge each traversed edge to itself. \\
        \bottomrule
    \end{tabularx}
\end{center}
\end{definition}

Note that by the algorithm specification a switch move is performed only when it costs less than the shortest local edge that it abandons.
So the cost of the switch move can be charged to the abandoned local edge.

First, consider which edges the different charge types charge.
\begin{lemma}\label{lem:charges_charge_types}
    The edge charges have the following properties:
    \begin{enumerate}[label=\alph*)]
        \item \label{item:charges_regular} Local moves and non-returning regular-edge switches combined charge every edge at most once.
        \item \label{item:charges_retreats} Retreats charge only tree edges not on the final base path, and each edge receives at most one such charge.
        \item \label{item:charges_return_switches} Returning switches only charge tree edges not on the final base path, and traverse those edges in the direction away from the cycle. Each edge receives at most one such charge.
        \item \label{item:charges_long_switch} There is at most one non-returning long-edge switch, so each edge receives at most one such charge. Tree edges being charged are traversed in the direction away from the cycle.
    \end{enumerate}
\end{lemma}

\begin{proof}
    \begin{enumerate}[label=\alph*)]
        \item By definition, a non-returning switch rules out a later local move or switch at that vertex with that edge as a local candidate.
        Additionally, a local move or switch for the edge can also not occur at the edge's other vertex since when the explorer reaches this, both edge vertices are visited.
        Finally, at most one local move along an edge is possible.
        \item Follows from Lemma \ref{lem:retreats}.
        \item Consider a returning switch leaving that occurs at $v$ when $y=N(v)$ is its nearest neighbor.
        Immediately after the switch, $v$ is an endpoint of the base while the explorer is at the other endpoint.
        Before the next step beginning at $v$, there can be no other switch: such a switch would move directly to $y$.
        Thus all actions before the next step beginning at $v$ are local extensions and retreats at the other end of the base. During those, $v$ remains an endpoint of the base path.
        The explorer must therefore return to $v$ by retreating. Then both base endpoints coincide at $v$, meaning every edge traversed by the returning switch from $v$ has been removed from the base by retreating.
        Since by \ref{item:charges_retreats} of this lemma, retreats traverse only tree edges outside the final base path, the same is true for the returning switch.
        
        Furthermore, by Lemma \ref{lem:retreats}, retreat edges are not again traversed later. So the retreat must have moved towards the cycle where the explorer finishes in Phase I. And the returning switch traversal was in the opposite direction, i.e., away from the cycle.

        This also means each edge is traversed at most once by a returning switch.
        \item The first part holds for the same reason as for non-returning regular-edge switches (see \ref{item:charges_regular}).
        The second part is true since the switch originates on the cycle.
    \end{enumerate}
\end{proof}

Next, consider how many charges different types of edges receive.
Remember that $P$ is the final base path when Phase I terminates.

\begin{lemma}\label{lem:charges_edge_types}
    Partition the set of tree edges $T$ as follows:
    \begin{itemize}
        \item $T_P := T\cap P$ -- the set of tree edges in the final base path
        \item $T_\text{I}$ -- the set of tree edges traversed in Phase I outside the final base path
        \item $T_\text{II}$ -- the set of tree edges not traversed in Phase I
    \end{itemize}
    Let $a(e)$ the number of traversals of (a tree edge) $e$ away from the cycle during Phase I.
    Then edges receive the following charges depending on their type:
    \begin{center}
        \renewcommand{\arraystretch}{1.2}
        \begin{tabular}{@{}lcc@{}}
            \toprule
            \textbf{Edge type}
            & \makecell{\textbf{No long edge or long} \\
                        \textbf{edge in local move}}
            & \makecell{\textbf{Long edge exists but} \\
                        \textbf{not in local move}} \\
            \midrule
            Cycle edges ($e\in C$)
                & $c(e)\leq 1$ & $c(e)\leq 2$ \\
            Tree edges on base path ($e\in T_P$)
                & $c(e)\leq 1$ & $c(e)\leq 2$ \\
            Traversed non-base tree edges ($e\in T_\text{I}$)
                & $c(e)\leq \min(3, 2+a(e))$ & $c(e)\leq  \min(4, 2+a(e))$ \\
            Untraversed tree edges ($e\in T_\text{II}$)
                & $c(e)\leq 1$ & $c(e)\leq 1$ \\
            Long edge ($e=\ell$)
                & $\ell=\bot$ or $c(\ell)=1$
                & $c(\ell)=0$ \\
            \bottomrule
        \end{tabular}
    \end{center}
    
\end{lemma}

\begin{proof}
    We prove the claims edge type by edge type:

    \textbf{Cycle edges:} If there is no long edge or the long edge is traversed in a local move, there is no non-returning long-edge switch charge. Lemma \ref{lem:charges_charge_types} shows that among the other charges, cycle edges receive at most one charge (either from a local move or a non-returning switch).
    On the other hand, if there is a non-returning long-edge switch, it adds at most one charge to a cycle edge.

    \textbf{Traversed tree edges on the final base path:} Follows from the same arguments as cycle edges.

    \textbf{Traversed tree edges outside the final base path:} Local moves, non-returning regular-edge switches and retreats contribute at most two charges in total by Lemma \ref{lem:charges_charge_types}\ref{item:charges_regular} and \ref{item:charges_retreats}.
    Additional charges can come from returning switches and a potential non-returning long-edge switch.
    There are at most $a(e)$ such charges since each involves a traversal away from the cycle by Lemma \ref{lem:charges_charge_types}\ref{item:charges_return_switches} and \ref{item:charges_long_switch}.
    This establishes the $2+a(e)$ limit.

    The respective limits of 3 and 4 also follow from Lemma \ref{lem:charges_charge_types}:
    The charges in \ref{item:charges_regular}, \ref{item:charges_retreats}, \ref{item:charges_return_switches} contribute at most one charge each.
    Additionally, a non-returning long-edge switch can add one charge. However, it does not exist when there is no long edge or the long edge is traversed in a local move.

    \textbf{Untraversed tree edges:} Only non-returning regular-edge switches charge edges they do not traverse. And by Lemma \ref{lem:charges_charge_types}\ref{item:charges_regular} they add at most one charge per edge.

    \textbf{Long edge:} Non-returning switches do not charge the long edge: Such a switch away from the long edge charges the traversed edges instead of the long edge, while a switch away from a regular edge charges that edges - and therefore not the long edge.
    Additionally, retreats and returning switches do not charge $\ell$ by Lemma \ref{lem:charges_charge_types}\ref{item:charges_retreats} and \ref{item:charges_return_switches}.
    What remains is a charge by a local move. Therefore, if the long edge is traversed by a local move, $c(\ell)=1$, and $c(\ell)=0$ otherwise.
    
\end{proof}

One final observation remains before proving the main theorem.

\begin{lemma}\label{lem:long_edge_bound}
    If the long cycle edge is traversed in a local move, then
    $$|\ell|\leq |C|-|\ell| + |T_P| + |T_\text{II}|.$$
\end{lemma}

\begin{proof}
    We distinguish two cases.
    
    \paragraph{Case 1: The long edge is never again traversed after the local move in Phase I.}
    Consider the moment in which the algorithm chooses the local move that traverses $\ell$.
    We argue that an alternative switch move existed and was considered at that moment.

    Assume the two base path endpoints coincided at that moment.
    By Lemma \ref{lem:cycle_vertices} both neighboring cycle vertices would be unvisited, and instead of $\ell$ the algorithm would have chosen the other incident cycle edge which is shorter.
    This contradiction shows that the base path must have had two distinct endpoints.
    By Lemma \ref{lem:unoccupied_endpoint}, the unoccupied endpoint is a frontier vertex.

    So the algorithm considers the switch move to the nearest neighbor of the unoccupied endpoint as an alternative switch move to the local move along $\ell$. Call this switch move $S_\ell$.
    Since $\ell$ was picked, $|\ell| \leq |S_\ell|$.
    The switch move $S_\ell$ can contain cycle edges apart from $\ell$, tree edges which are part of the base at that time, and one untraversed tree edge.
    The total cost of the cycle edges is at most $|C|-|\ell|$.
    With the explorer not traversing $\ell$ again, it never returns to the base path part in $S_\ell$.
    In particular, no retreat occurs there and the base tree edges in $S_\ell$ remain on the base path until the end of Phase I, which means they are in $T_P$.
    Moreover, the untraversed edge in $S_\ell$ remains untraversed and is therefore in $T_\text{II}$.
    Together, this implies
    $$|S_\ell| \leq |C|-|\ell| + |T_P| + |T_\text{II}|.$$

    \paragraph{Case 2: The long edge is traversed again after the local move in Phase I.}
    Consider the last such traversal in Phase I. It must occur during a switch move, since there can be no second local move along $\ell$ and retreats do not traverse cycle edges.
    The edge $e_\ell$ that is abandoned by the switch must be longer than the switch move traversing $\ell$, meaning $|e_\ell| > |\ell|$. Since all other cycle edges are shorter than $\ell$, $e_\ell$ must be a tree edge.
    With the explorer not traversing $\ell$ again, it never returns to the base path endpoint at $e_\ell$ during Phase I, implying that $e_\ell$ remains untraversed.
    In particular, this means $e_\ell\in T_\text{II}$ and
    $$|\ell| \leq |e_\ell| \leq |T_\text{II}|.$$
\end{proof}

\begin{theorem}\label{thm:algo_competitive_ratio}
DualExplore is 2-competitive on unicyclic graphs, i.e. $\ALG \leq 2 \OPT$ for all unicyclic graphs and starting points.
\end{theorem}

\begin{proof}

Denote by $n(e)$ the number of traversals of $e$ during Phase I and remember that $a(e)$ is the number of traversals of (a tree edge) $e$ away from the cycle.
Since Phase I ends at a cycle vertex,
$$n(e) = 2a(e) + \mathbbm{1}_{\{e\in P_s\}}\qquad \forall e\in T_\text{I}.$$
To see this, note that if the cycle and $s$ lie on the same side of $e$, each traversal away from the cycle must be matched by one toward it.
If the cycle and $s$ lie on different sides of $e$, i.e., $e\in P_s$, there is one additional traversal toward the cycle.

Together with $c(e)\leq 2+a(e)$ from Lemma \ref{lem:charges_edge_types}, we deduce
\begin{equation}\label{eq:charges_away}
    2c(e)-n(e) + \mathbbm{1}_{\{e\in P_s\}} = 2 \left( c(e)-a(e) \right) \leq 4 \qquad \forall\, e\in T_\text{I}.
\end{equation}

Let $\ALG_1$ be the total cost of the algorithm when using $R_1$ in Phase II.
$R_1$ reverses the explorer's Phase I walk (which costs at most $\sum_{e}c(e)|e|$) leaving out all traversals not in $P$ (which cost $\sum_{e\in T_\text{I}} n(e)|e|$ in total). Hence,
$$|R_1| \leq \sum_{e}c(e)|e| - \sum_{e\in T_\text{I}} n(e)|e| + |P_s|.$$
Adding the cost of Phase I and the DFS traversals of previously untraversed edges in Phase II,
\begin{align*}
    \ALG_1 &\leq 2\sum_{e}c(e)|e| - \sum_{e\in T_\text{I}} n(e)|e| +|P_s| + 2|T_\text{II}|\\
    &= 2\sum_{e\notin T_\text{I}}c(e)|e| +\sum_{e\in T_\text{I}} \left(2c(e) - n(e) + \mathbbm{1}_{\{e\in P_s\}} \right)|e| + 2|T_\text{II}|.
\end{align*}
Inserting \eqref{eq:charges_away} yields
\begin{equation}\label{eq:ALG1}
    \ALG_1 \leq 2\sum_{e\notin T_\text{I}}c(e)|e| + 4|T_\text{I}| + 2|T_\text{II}|.
\end{equation}

Now we are ready to prove the theorem's statement.

\paragraph{Case 1: No long edges exists.}
By Lemma \ref{lem:charges_edge_types}, edges in $C$, $T_P$ and $T_\text{II}$ are charged at most once, which together with \eqref{eq:ALG1} implies
\begin{equation*}
    \ALG_1 \leq 2(|C| + |T_P| + |T_\text{II}|) + 4|T_\text{I}| + 2|T_\text{II}| \leq 2|C|+4|T| = 2\OPT.
\end{equation*}

\paragraph{Case 2: A long edge exists but is never traversed in a local move.}
In this case, the long edge is not charged by Lemma \ref{lem:charges_edge_types} while the other cycle edges and the base path tree edges can be charged twice.
Inserting these bounds into \eqref{eq:ALG1} yields
\begin{equation*}
    \ALG_1 \leq 2 \left( 2(|C|-|\ell|) + 2|T_P| + |T_\text{II}| \right) + 4|T_\text{I}| + 2|T_\text{II}| = 4(|C|-|\ell|)+4|T| = 2\OPT.
\end{equation*}

\paragraph{Case 3: A long edge exists and is traversed in a local move.}

Let $\ALG_2$ be the total cost of the algorithm when using $R_2$ in Phase II.
The traversal of the tree $(C \setminus \ell) \cup T_P$ costs at most $2(|C|-|\ell| + |T_P|)$.
So the total cost when using $R_2$ is at most
\begin{equation*}
    \ALG_2 \leq \sum_e c(e)|e| + 2(|C|-|\ell| + |T_P|) + 2|T_\text{II}| + |P_s|.
\end{equation*}
The bounds on the edge charges in Lemma \ref{lem:charges_edge_types} imply
\begin{equation*}
    \sum_e c(e)|e| \leq |C|+|T_P|+3|T_\text{I}|+|T_\text{II}|.
\end{equation*}
Additionally, observe that $P_s\subset T_I$ and therefore $|P_s|\leq |T_I|$ since by definition it consists of traversed edges outside $P$, which are tree edges by Corollary \ref{cor:cycle_vertices}.

Inserting the previous two observations into the bound on $\ALG_2$ yields
\begin{equation*}
    \ALG_2 \leq 3|C| - 2|\ell| + 3|T_P| + 4|T_\text{I}| + 3|T_\text{II}|.
\end{equation*}
Finally, using Lemma \ref{lem:long_edge_bound} we deduce
\begin{equation*}
    \ALG_2 \leq 4(|C|-|\ell|)+4(|T_P| + |T_\text{I}| + |T_{\text{II}}|) = 2\OPT.
\end{equation*}

\end{proof}

\paragraph{AI Disclaimer}
The improved algorithm and upper bound were obtained through a dialog with OpenAI's GPT-6.2 Sol.
The author subsequently restructured, wrote, and verified the proof.


\bibliographystyle{plainurl}
\bibliography{references}

\end{document}

%% file: algo_phase_I.tex
\begin{figure}[htbp]
    \centering
    \begin{tikzpicture}[
        scale=0.85,
        font=\small,
        traversed/.style={
            black,
            line width=0.9pt
        },
        seen/.style={
            black,
            line width=0.9pt,
            dash pattern=on 5pt off 3pt
        },
        unseen/.style={
            black!45,
            line width=0.7pt,
            dash pattern=on 1.5pt off 2pt
        },
        visitedvertex/.style={
            circle,
            fill=black,
            inner sep=2pt
        },
        seenvertex/.style={
            circle,
            draw=black,
            fill=white,
            inner sep=1.8pt
        },
        unseenvertex/.style={
            circle,
            draw=black!45,
            fill=white,
            inner sep=1.8pt
        },
        basepath/.style={
            black!15,
            line width=10pt,
            line cap=round,
            line join=round
        },
        startpath/.style={
            black!30,
            line width=7pt,
            dash pattern=on 6pt off 4pt,
            line cap=butt,
            line join=round
        },
        legendlabel/.style={
            anchor=west,
            inner sep=0pt,
            font=\footnotesize
        }
    ]

    \coordinate (c1) at (180:2);
    \coordinate (c2) at (155:2);
    \coordinate (z)  at (115:2);
    \coordinate (c4) at (65:2);
    \coordinate (c5) at (-25:2);
    \coordinate (x)  at (-105:2);

    \coordinate (b) at (-2.7,0);

    \coordinate (s1) at (115:2.9);
    \coordinate (s)  at (115:3.8);

    \coordinate (w1) at (-2.30,3.65);
    \coordinate (w2) at (-1.95,2.80);

    \coordinate (t1) at (1.95,2.55);
    \coordinate (t2) at (2.25,3.35);
    \coordinate (t3) at (2.95,2.6);

    \coordinate (u1) at (-7.0,-2.2);
    \coordinate (v1) at (-7.6,-3.05);
    \coordinate (v4) at (-7.9,-1.85);

    \coordinate (u2) at (-25:4.8);
    \coordinate (u3) at (-105:3.2);

    \coordinate (v2) at (5.15,-2.5);
    \coordinate (v5) at (4.45,-3);
    \coordinate (v6) at (-1.65,-3.8);
    \coordinate (v7) at (-0.3,-4);
    \coordinate (v8) at (5.85,-2.95);

    \draw[startpath] (s)--(s1)--(z);

    \draw[basepath]
        (b)--(c1)--(c2)--(z)--(c4)--(c5)--(x);

    \draw[traversed]
        (c1)--(c2)--(z)--(c4)--(c5)--(x);

    \draw[seen] (x)--(c1);

    \draw[traversed] (b)--(c1);
    \draw[traversed] (s)--(s1)--(z);
    \draw[traversed] (c4)--(t1)--(t2);
    \draw[traversed] (t1)--(t3);
    \draw[traversed] (s)--(w1);
    \draw[traversed] (s1)--(w2);

    \draw[seen] (b)--(u1);
    \draw[seen] (c5)--(u2);
    \draw[seen] (x)--(u3);

    \draw[unseen] (u1)--(v1);
    \draw[unseen] (u1)--(v4);
    \draw[unseen] (u2)--(v2)--(v8);
    \draw[unseen] (u2)--(v5);
    \draw[unseen] (u3)--(v6);
    \draw[unseen] (u3)--(v7);

    \foreach \v in {c1,c2,z,c4,c5,x,b,s1,s,t1,t2,t3,w1,w2}
        \node[visitedvertex] at (\v) {};

    \foreach \v in {u1,u2,u3}
        \node[seenvertex] at (\v) {};

    \foreach \v in {v1,v2,v4,v5,v6,v7,v8}
        \node[unseenvertex] at (\v) {};

    \draw[black,line width=0.7pt] (x) circle (4pt);

    \node[above right=1pt] at (s) {$s$};
    \node[below right=2pt] at (x) {$x$};
    \node at (1.70,0.70) {$P$};
    \node at (-0.78,2.85) {$P_s$};

\begin{scope}[font=\footnotesize]

    \draw[traversed] (-9.4765,3.5)--(-8.2765,3.5);
    \node[legendlabel] at (-7.9765,3.5)
        {Traversed};

    \draw[seen] (-9.4765,2.9)--(-8.2765,2.9);
    \node[legendlabel] at (-7.9765,2.9)
        {Seen, not traversed};

    \draw[unseen] (-9.4765,2.3)--(-8.2765,2.3);
    \node[legendlabel] at (-7.9765,2.3)
        {Unseen};

    \draw[basepath,line cap=butt]
        (-9.4765,1.7)--(-8.2765,1.7);
    \draw[traversed] (-9.4765,1.7)--(-8.2765,1.7);
    \node[legendlabel] at (-7.9765,1.7)
        {$P$: the final base path};

    \draw[startpath] (-9.4765,1.1)--(-8.2765,1.1);
    \draw[traversed] (-9.4765,1.1)--(-8.2765,1.1);
    \node[legendlabel] at (-7.9765,1.1)
        {$P_s$: path from $s$ to $P$};

\end{scope}
    
    \end{tikzpicture}
    \caption{Example configuration at the end of Phase~I.
    The explorer starts at $s$ and completes the exploration of the unique cycle upon reaching $x$.}
    \label{fig:phase1-termination}
\end{figure}
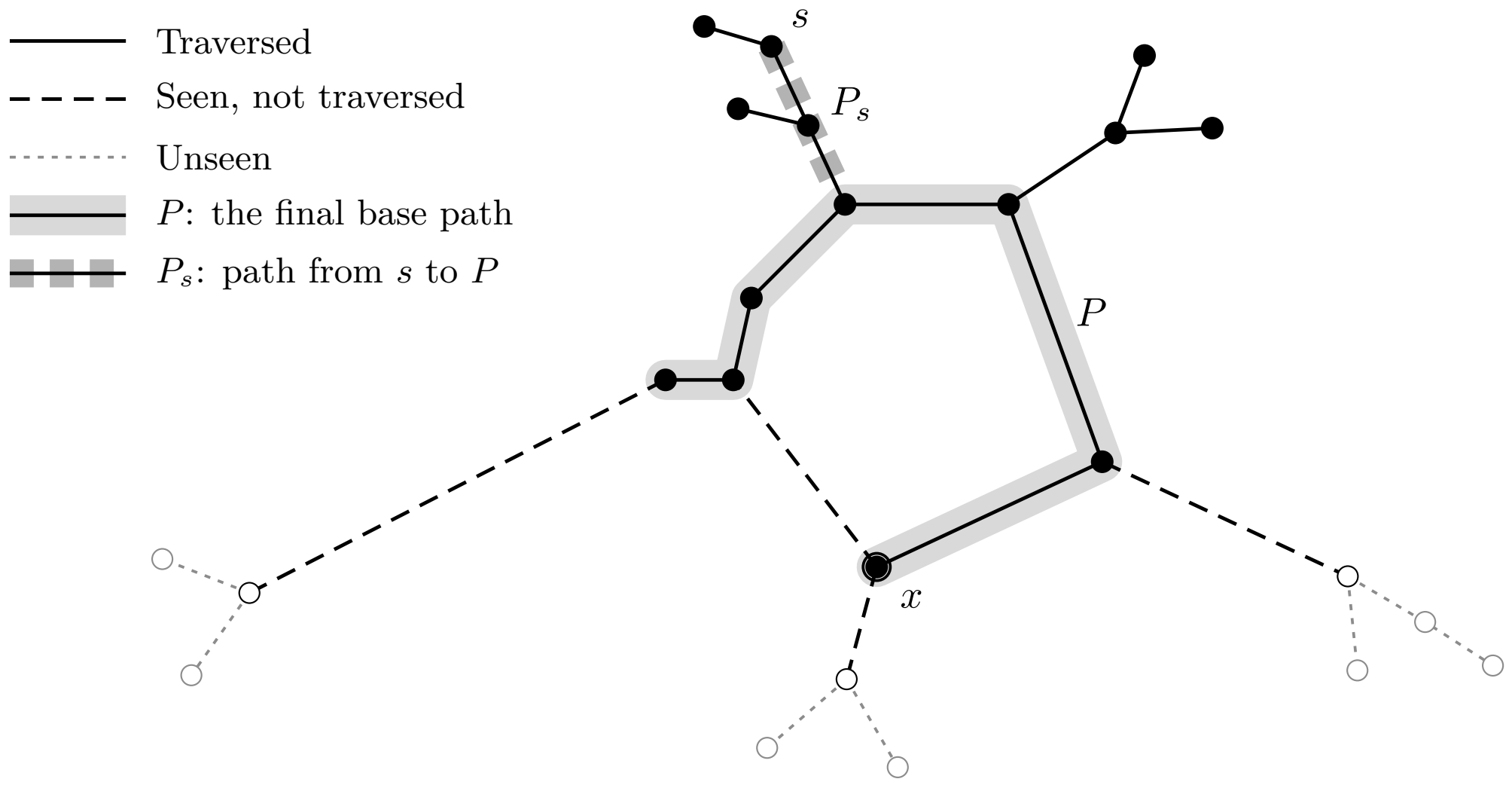

%% file: references.bib
@article{kobayashi2024,
  author  = {Kobayashi, Koji M. and Li, Ying},
  title   = {An improved upper bound for the online graph exploration problem on unicyclic graphs},
  journal = {Journal of Combinatorial Optimization},
  year    = {2024},
  month   = jul,
  volume  = {48},
  number  = {1},
  pages   = {4},
  issn    = {1573-2886},
  doi     = {10.1007/s10878-024-01192-0},
  url     = {https://doi.org/10.1007/s10878-024-01192-0}
}

@article{brandt2020,
    title = {Online graph exploration on a restricted graph class: Optimal solutions for tadpole graphs},
    journal = {Theoretical Computer Science},
    volume = {839},
    pages = {176-185},
    year = {2020},
    issn = {0304-3975},
    doi = {https://doi.org/10.1016/j.tcs.2020.06.007},
    url = {https://www.sciencedirect.com/science/article/pii/S0304397520303431},
    author = {Sebastian Brandt and Klaus-Tycho Foerster and Jonathan Maurer and Roger Wattenhofer},
}

@InProceedings{dobrev2012,
    author="Dobrev, Stefan
    and Kr{\'a}lovi{\v{c}}, Rastislav
    and Markou, Euripides",
    editor="Even, Guy
    and Halld{\'o}rsson, Magn{\'u}s M.",
    title="Online Graph Exploration with Advice",
    booktitle="Structural Information and Communication Complexity",
    year="2012",
    publisher="Springer Berlin Heidelberg",
    address="Berlin, Heidelberg",
    pages="267--278",
    isbn="978-3-642-31104-8"
}

@article{birx2021,
    title = {An improved lower bound for competitive graph exploration},
    journal = {Theoretical Computer Science},
    volume = {868},
    pages = {65-86},
    year = {2021},
    issn = {0304-3975},
    doi = {https://doi.org/10.1016/j.tcs.2021.04.003},
    url = {https://www.sciencedirect.com/science/article/pii/S0304397521002073},
    author = {Alexander Birx and Yann Disser and Alexander V. Hopp and Christina Karousatou},
}

@inproceedings{baligacs2026lower,
  author    = {Balig{\'a}cs, J{\'u}lia},
  title     = {A lower bound of 4 for online graph exploration},
  booktitle = {Proceedings of the 17th Latin American Theoretical Informatics Symposium (LATIN)},
  year      = {2026}
}

@misc{baligacs2026a,
  author        = {Balig{\'a}cs, J{\'u}lia},
  title         = {Sublogarithmic online graph exploration},
  year          = {2026},
  eprint        = {2611.14827},
  archivePrefix = {arXiv},
  url           = {https://arxiv.org/abs/2611.14827}
}

@misc{baligacs2026b,
  author        = {Balig{\'a}cs, J{\'u}lia and Coester, Christian and Zbysi{\'n}ski, Marek},
  title         = {Constant-competitive online graph exploration},
  year          = {2026},
  eprint        = {2612.00170},
  archivePrefix = {arXiv},
  primaryClass  = {cs.DS},
  url           = {https://arxiv.org/abs/2612.00170v1},
  doi           = {10.48550/arXiv.2612.00170}
}

@misc{klimm2026,
  author        = {Klimm, Max},
  title         = {A sublogarithmic competitive algorithm for online graph exploration},
  year          = {2026},
  eprint        = {2611.14755},
  archivePrefix = {arXiv},
  url           = {https://arxiv.org/abs/2611.14755}
}

@article{kalyanasundaram1994,
  author  = {Kalyanasundaram, Bala and Pruhs, Kirk R.},
  title   = {Constructing competitive tours from local information},
  journal = {Theoretical Computer Science},
  volume  = {130},
  number  = {1},
  pages   = {125--138},
  year    = {1994}
}

@article{miyazaki2009,
  author  = {Miyazaki, Shuichi and Morimoto, Naoyuki and Okabe, Yasuo},
  title   = {The online graph exploration problem on restricted graphs},
  journal = {IEICE Transactions on Information and Systems},
  volume  = {E92-D},
  number  = {9},
  pages   = {1620--1627},
  year    = {2009}
}

@article{fritsch2021,
    title = {Online graph exploration on trees, unicyclic graphs and cactus graphs},
    journal = {Information Processing Letters},
    volume = {168},
    pages = {106096},
    year = {2021},
    issn = {0020-0190},
    doi = {https://doi.org/10.1016/j.ipl.2021.106096},
    url = {https://www.sciencedirect.com/science/article/pii/S0020019021000107},
    author = {Robin Fritsch},
}

@article{megow2012,
  author  = {Megow, N. and Mehlhorn, K. and Schweitzer, P.},
  title   = {Online graph exploration: New results on old and new algorithms},
  journal = {Theoretical Computer Science},
  volume  = {463},
  pages   = {62--72},
  year    = {2012}
}
